# Floquet-Engineered Pseudo-Spins Protected by Space-Time Symmetries

Foster Sabatino[1,4],[*] Franco Nori[2,3], and Alexander B. Khanikaev[1,4][†]

[1] *CREOL, The College of Optics and Photonics, University of Central Florida, Orlando, Florida 32816, USA*
[2] *Center for Quantum Computing, RIKEN, Wakoshi, Saitama, 351-0198, Japan*
[3] *Physics Department, The University of Michigan, Ann Arbor, Michigan 48109-1040, USA and*
[4] *Department of Physics, University of Central Florida, Orlando, Florida 32816, USA*

Symmetry concepts play an increasingly important role in responses of engineered materials and synthetic matter, from designer excitations to novel topological phases. One direction of this research was focused on synthetic pseudo-spins — binary degrees of freedom that enable topological phenomena or could be used for encoding quantum information. Here we propose a novel approach to introduce pseudo-spin based on Floquet engineering. We consider a one-dimensional (1D) lattice where Floquet modulation gives rise to a synthetic space-time symmetry which serves as a pseudo-spin generator. We present an analytical theory of such pseudo-spin Floquet engineering in a generalized 1D tight-binding model with nontrivial topological properties. The presence of pseudo-spin degenerate topological boundary modes is then confirmed, and the possibility of pseudo-spin-flip operations through adiabatic evolutions is demonstrated. Our work lays a pathway based on Floquet engineered symmetries for the generation of synthetic degrees of freedom with the possibility of their dynamic control for quantum information processing.

*Introduction*—Engineered material systems endowed with synthetic degrees of freedom, referred to as pseudo-spins, have been of great interest across diverse physical platforms from acoustics and mechanics to electromagnetics and photonics. The pseudo-spins have been especially fruitful in attaining polarized one-way transport, and increasingly so for novel approaches to manipulate classical and generate quantum states of light [1–8]. The prime example of pseudo-spin engineering is the emulation of topological phases of classical waves (and non-interaction bosons) by emulating the quantum spin-Hall effect (QSHE). The QSHE cannot be directly realized for either light or sound due to the bosonic nature of the underlying excitations. Unlike their fermionic counterpart whose time-reversal (TR) operator satisfies $T_f^2 = -1$, for the bosonic TR operator $T_b^2 = 1$. Thus, there is no analog of Kramers' theorem which guarantees the presence of two spin components (TR symmetry partners) as long as the TR symmetry is present [9]. This drastically restricts the allowed topological phases attainable in classical-wave systems [10].

The standard classification of topological phases relies on determining whether a system has TR symmetry, chiral symmetry (CS), and particle-hole symmetry (PHS) [10]. However, much work has gone into realizing topological phases protected by broader classes of symmetries. Certain symmetries that can be engineered within a system, for example electromagnetic duality, crystalline symmetries, or nonsymmorphic symmetries, can result in symmetry operators which behave like a (pseudo-)fermionic TR and allow for a richer classification of topological phases which includes a QSHE [1, 11–15].

An alternative route to topological phases, such as the Chern insulator and QSHE, lies through Floquet modulation, where a system is driven periodically in time [16–23]. Engaging the time-dimension allows one to expand the symmetry classification by adding operations in time, such as translation and TR, as well as combining them with operations of space symmetry groups [24, 25]. Floquet engineering also offers other novel *anomalous* topological phases that host topological states ($\pi$ modes) unique to Floquet systems [26–30]. In photonics, Floquet topological insulators were originally introduced in laser-written two-dimensional waveguide arrays [31–36], thus emulating the modulation in time [31, 37]. Floquet phases have also attracted interest in 1D photonic systems, which can be considered more relevant for practical applications in integrated photonics, such as waveguide arrays where waveguides are spatially modulated along the direction of propagation [30, 38–43]. Topological Floquet phases have also been studied with true temporal modulation (e.g. of the permittivity of a material) [44–46] with recent successful experimental realizations [45, 47].

Aiming at enriching the physics through the use of hybrid space-time symmetries and to enable new expanded functionality, here we propose a new approach to Floquet-engineering pseudo-spin. We develop an analytical theory of a generalized SSH (Su-Schrieffer-Heeger) model [48] of a 1D lattice with four sites in a unit cell, in which a deliberate Floquet modulation protocol leads to an *emergent* fermionic TR symmetry and a pseudo-spin degree of freedom. By focusing on two specific modulation protocols, we identify two distinct regimes: one with CS being preserved, and another one with the CS being broken, but the PHS being preserved. By adjoin-ing two different lattices, one can form a proper interface that hosts pseudo-spin-full $\pi$ degenerate boundary modes. These modes are related to one another by a hybrid space-time symmetry which acts as a pseudo-fermionic TR symmetry. Additionally, we show that through appropriate adiabatic evolution of the system, these modes can undergo a pseudo-spin-flip thus realizing an X-gate via dynamic re-programming of the Floquet systems.

[*] Contact author: fhsabatino@gmail.com
[†] Contact author: alexander.khanikaev@ucf.edu

*Model*—The proposed model system consists of a 1D periodic lattice with a four-site unit cell [(Fig. 1 (a)], with the four (scalar) degrees of freedom to be used as a basis for the engineered four-spinor. We consider a nearest-neighbor tight-binding model with lattice constant $a_0$ and static hoppings $\kappa_0$. As shown by the solid blue lines in Fig. 1(b), without any added Floquet modulation, the band structure consists of four bands exhibiting three double degeneracies at the high symmetry points $k_x = 0$ and $k_x = \pm\pi/a_0$, the center and edges of the Brillouin zone, respectively. The latter two degeneracies will be used to engineer a desirable Dirac-like four-spinor modal structure for generation of the fermionic TR operator and the pseudo-spin.

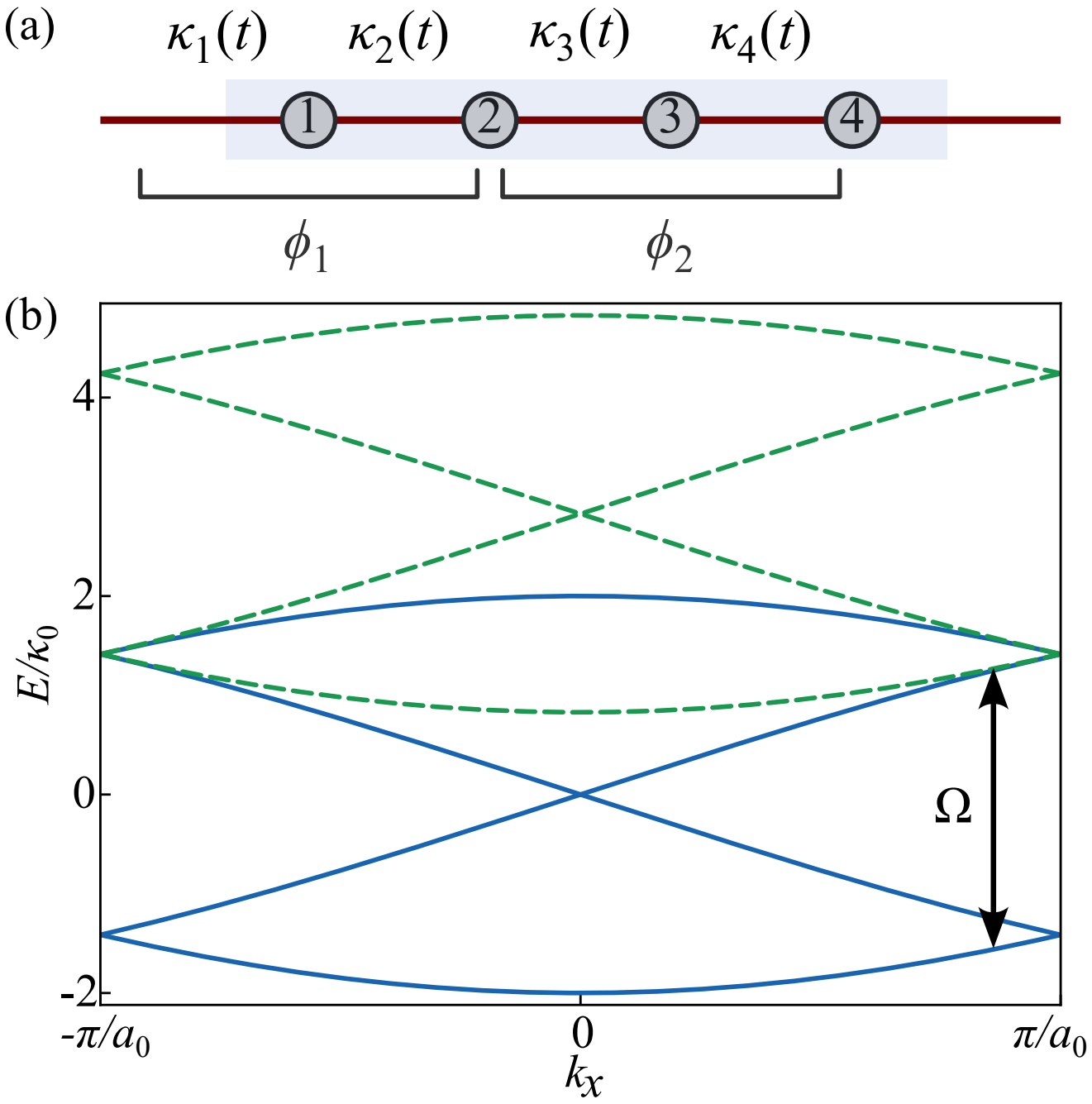

FIG. 1: (a) Schematic of a four-site unit cell with time-dependent couplings. The couplings $\kappa_1, \kappa_2$ and $\kappa_3, \kappa_4$ are driven with phases $\phi_1$ and $\phi_2$, respectively. (b) Bulk band structure of the unperturbed lattice is shown by the solid blue line. The dashed green line is a replica of the band structure shifted by the Floquet drive frequency $\Omega$, which gives rise to a four-fold degeneracy at $k_x = \pm\pi/a_0$.

To introduce the required Floquet physics, we then periodically modulate the hoppings in time with frequency $\Omega$, which, as shown below, is sufficient to engineer a pseudo-fermionic TR symmetry. The “instantaneous” Hamiltonian of the system is given by

$$\widehat{H}(k_x, t) = \begin{pmatrix} 0 & \kappa_2 & 0 & \kappa_1 e^{-ik_x a_0} \\ \kappa_2 & 0 & \kappa_3 & 0 \\ 0 & \kappa_3 & 0 & \kappa_4 \\ \kappa_1 e^{ik_x a_0} & 0 & \kappa_4 & 0 \end{pmatrix}, \tag{1}$$

where $\kappa_{1/2}(t) = \kappa_0 \pm \Delta_1 \cos(\Omega t + \phi_1)$, and $\kappa_{3/4}(t) = \kappa_0 \pm \Delta_2 \cos(\Omega t + \phi_2)$. The Hamiltonian satisfies $\widehat{H}(k_x, t + T) = \widehat{H}(k_x, t)$, where $T = 2\pi/\Omega$ is the modulation period; which, from the Floquet theorem, yields an eigenvalue problem with eigenvalues corresponding to the quasienergy $E$.

As mentioned above, in the unperturbed case without any Floquet modulation, the band structure contains two (doubly) degenerate points at the edge of the Brillouin zone, $k_x = \pi/a_0$. It can be shown from the tight-binding Hamiltonian that the values at which these points of degeneracy occur at are $E^{\pm} = \pm\sqrt{2}\kappa_0$. The desirable four-fold degeneracy in the spectrum can then be produced by modulating the system with the frequency $\Omega = E^{+} - E^{-} = 2\sqrt{2}\kappa_0$. As can be seen by the dashed lines in Fig. 1(b), in the limit of zero modulation strength such modulation precisely gives rise to a four-fold degeneracy at the edges of the Brillouin zone, where a replica of the band structure for the unmodulated lattice is shifted by $\Omega$ due to the Floquet modulation.

In what follows, we focus on two separate modulation protocols: (1) where $\Delta_1 = 0$, so only bonds $\kappa_3$ and $\kappa_4$ are modulated, and (2) where $\Delta_1 = \Delta_2$, so all bonds are modulated with equal amplitude, but different phases $\phi_1 \neq \phi_2$. To grasp a better intuition in the physics of pseudospin formation, we consider an effective Hamiltonian description based on perturbation theory near the Brillouin zone edge $k_x = \pi/a_0$, and the modal structure near the point of four-fold degeneracy is analyzed for both regimes of modulation from expanding Eq. (1) in Floquet orders. Analytic expressions of edge modes formed from a domain wall can then be found in an effective pseudospin basis and full time-dependent solutions can be reconstructed. In both cases of the modulation considered, we find a pseudo-fermionic TR that relates the degenerate edge modes.

*Effective hamiltonian*—We first consider protocol (1), for which the effective Hamiltonian of the four-band subspace around $k_x = \pi/a_0 + \delta k_x$ and $E = E^{+} = \Omega/2$ is given by

$$\widehat{H}_{\text{eff}} = v_D\, \delta k_x \widehat{\Gamma}_0 + \frac{\Delta_2 \cos(\phi_2)}{2\sqrt{2}} \widehat{\Gamma}_1 + \frac{\Delta_2 \sin(\phi_2)}{2\sqrt{2}} \widehat{\Gamma}_2, \tag{2}$$

where $v_D = a_0\kappa_0/(2\sqrt{2})$ is the Dirac velocity and the $\widehat{\Gamma}_i$ $(i = 0, 1, 2)$ matrices are given by $\widehat{\Gamma}_0 = \hat{\sigma}_0 \otimes \hat{\sigma}_2$, $\widehat{\Gamma}_1 = -\hat{\sigma}_3 \otimes \hat{\sigma}_1$, $\widehat{\Gamma}_2 = -\hat{\sigma}_2 \otimes \hat{\sigma}_1$, with $\hat{\sigma}_i$ $(i = 1, 2, 3)$ being the Pauli matrices and $\hat{\sigma}_0$ the $2 \times 2$ identity matrix. See End Matter for details of the effective Hamiltonian derivation. The $\widehat{\Gamma}_i$ matrices mutually anticommute among one another, which makes the two last terms independent “masses”, $m_1 = \Delta_2 \cos(\phi_2)/(2\sqrt{2})$ and $m_2 = \Delta_2 \sin(\phi_2)/(2\sqrt{2})$, enabling two independent phase-controlled ways for opening a band gap. Through Floquet modulation of on-site terms it is also possible to create synthetic gauge fields which shift the Dirac crossings in momentum space (Supplemental Material), which, however, is not used here.

The effective Hamiltonian in Eq. (2) acts on the basis of effective pseudo-spin sectors defined by the four-component spinor $\Psi_{\text{eff}} = (\psi_{\downarrow}, \psi_{\uparrow})^T_{\text{eff}}$ consisting of effective pseudo-spin-up and pseudo-spin-down spinors, and where the subscript “eff” emphasizes that the modes are in the effective basis obtained from the Floquet-expanded Hamiltonian,

$$\widehat{H}_{\text{eff}} \Psi_{\text{eff}} = \delta E \, \Psi_{\text{eff}}, \tag{3}$$

where $\delta E$ represents the deviation from $E^+ = \Omega/2$.

With $\Delta_1 = 0$, the instantaneous Hamiltonian Eq. (1) has chiral symmetry both when $\phi_2 = 0$ and $\phi_2 = \pi$ with the same choice of temporal gauge,

$$\widehat{\Sigma} \widehat{H}(k_x, t) \widehat{\Sigma} = -\widehat{H}(k_x, T - t), \tag{4}$$

where $\widehat{\Sigma} = \hat{\sigma}_0 \otimes \hat{\sigma}_z$ is the chiral symmetry operator [29]. When $\phi_2 = 0$, the effective Hamiltonian reduces to two decoupled block matrices which act on the pseudospin sectors:

$$\widehat{H}_{\text{eff}} \Psi_{\text{eff}} = \begin{pmatrix} \widehat{H}_{\downarrow} & \mathbf{0} \\ \mathbf{0} & \widehat{H}_{\uparrow} \end{pmatrix} \begin{pmatrix} \psi_{\downarrow} \\ \psi_{\uparrow} \end{pmatrix}_{\text{eff}} \tag{5}$$

where

$$\widehat{H}_{\uparrow/\downarrow} = \begin{pmatrix} 0 & -iv_D \, \delta k_x \pm \frac{\Delta_2}{2\sqrt{2}} \\ iv_D \, \delta k_x \pm \frac{\Delta_2}{2\sqrt{2}} & 0 \end{pmatrix}. \tag{6}$$

The pseudospin operator defined in this basis as $\widehat{S}_{z,\text{eff}} = -\sigma_z \otimes \sigma_0$, yields a corresponding time-dependent operator, $\widehat{S}_z(t)$, which acts on the tight-binding site basis (Supplemental Material).

The effective Hamiltonian for $\phi_2 = \pi$ is given by the same expression in Eq. (6) with the sign of $\Delta_2$ reversed. Since $\Delta_2$ acts as a mass term that reverses its sign when $\phi_2 = 0$ changes to $\phi_2 = \pi$, the formation of a domain wall between two such lattices will give rise to two exponentially localized states that are degenerate in pseudo-spin (spin-up $\uparrow$ and spin-down $\downarrow$) [49]. The existence of two degenerate modes pinned at $E = \Omega/2$ can also be understood from the values of the topological invariant, winding $\nu_\pi$, characterizing the $\pi$ gap in 1D chiral symmetric systems [24, 28]. The value of the invariant of the system was calculated to be $\nu_\pi = -1$ when $\phi_2 = 0$ and $\nu_\pi = 1$ when $\phi_2 = \pi$. This difference in value for the invariant of 2 further explains the presence of the degenerate $\pi$ modes. See Supplemental Material for details of the topological invariant calculation.

By applying the inverse transformation that led to the effective Hamiltonian, we obtain the edge mode solutions derived from the continuum model in the original basis of expanded Floquet orders. With the $\phi_2 = 0$ domain to the left of the $\phi_2 = \pi$ domain, the reconstructed time-dependent analytical expressions are

$$\begin{aligned} |\psi_{\uparrow}(t)\rangle = & \sum_n f_n(t) [(-i \sin(\Omega t/2) \, |n, w_3\rangle \\ & + \frac{\cos(\Omega t/2)}{\sqrt{2}} \, |n, w_2\rangle + \frac{\cos(\Omega t/2)}{\sqrt{2}} \, |n, w_4\rangle], \end{aligned} \tag{7}$$

$$\begin{aligned} |\psi_{\downarrow}(t)\rangle = & \sum_n f_n(t) [i \sin(\Omega t/2) \, |n, w_1\rangle \\ & - \frac{\cos(\Omega t/2)}{\sqrt{2}} \, |n, w_2\rangle + \frac{\cos(\Omega t/2)}{\sqrt{2}} \, |n, w_4\rangle], \end{aligned} \tag{8}$$

where

$$f_n(t) = (-1)^n \sqrt{\frac{\Delta_2}{a_0 \kappa_0}} e^{-\frac{\Delta_2}{a_0 \kappa_0} |x_n|} e^{-iEt} e^{i\Omega t/2}, \tag{9}$$

$|n, w_j\rangle$ represents a single mode localized to the $j$-th site of unit cell $n$ and $x_n$ is the position of the $n$-th unit cell. These pseudospin states are eigenstates of $\widehat{S}_z(t)$ and satisfy $\langle \psi_{\uparrow}(t)| \, \widehat{S}_z(t) \, |\psi_{\uparrow}(t)\rangle = 1$ and $\langle \psi_{\downarrow}(t)| \, \widehat{S}_z(t) \, |\psi_{\downarrow}(t)\rangle = -1$.

*Pseudo-time-reversal symmetries*—The modes given by Eqs. (7,8) are related by a pseudo TR symmetry $\widehat{\mathcal{T}}' = \widehat{A}_1 \widehat{\mathcal{K}}$, where $\widehat{\mathcal{K}}$ denotes complex conjugation and $\widehat{A}_1 = \widehat{U} \circ \widetilde{T}$, is a combination of a spatial and temporal transformation. The operator $\widetilde{T}$ takes $t \to T/2 - t$, and $\widehat{U}$ is given by

$$\widehat{U} = \frac{1}{\sqrt{2}} \begin{pmatrix} 0 & 1 & 0 & 1 \\ -1 & 0 & 1 & 0 \\ 0 & -1 & 0 & 1 \\ -1 & 0 & -1 & 0 \end{pmatrix}, \tag{10}$$

which is represented in the tight-binding site basis. This operator, $\widehat{\mathcal{T}}'$, commutes with the Hamiltonian at $k_x = \pi/a_0$,

$$\widehat{\mathcal{T}}' \widehat{H}(k_x = \pi/a_0, t) (\widehat{\mathcal{T}}')^{-1} = \widehat{H}(k_x = \pi/a_0, t), \tag{11}$$

satisfies $(\widehat{\mathcal{T}}')^2 = -1$, and transforms the pseudo-spin states into one another: $\widehat{\mathcal{T}}' \left|\psi_{\uparrow/\downarrow}(t)\right\rangle = \mp \left|\psi_{\downarrow/\uparrow}(t)\right\rangle$, thus establishing associated space-time symmetry operation as a pseudo-fermionic TR symmetry.

Now we focus on protocol (2), for which the time-dependent Hamiltonian, Eq. (1) no longer preserves chiral symmetry. However, the Hamiltonian does have particle-hole symmetry:

$$\widehat{C} \widehat{H}(k_x, t) \widehat{C} = -\widehat{H}(-k_x, t), \tag{12}$$

where $\widehat{C} = \widehat{\Sigma}\widehat{\mathcal{K}}$. In this case, the system also has a space-time symmetry consisting of a translation by half a unit cell combined with a temporal transformation. The Hamiltonian $\widehat{H}(k_x, t)$ satisfies

$$\widehat{G}_{1/2}(k_x)\widehat{H}^*(k_x, t)\widehat{G}^\dagger_{1/2}(k_x) = \widehat{H}\left(-k_x, -t - \frac{2\bar{\phi}}{\Omega}\right), \tag{13}$$

where $\widehat{G}_{1/2}(k_x)$ is the operator denoting a half-unit-cell translation and $\bar{\phi} = (\phi_1 + \phi_2)/2$. This symmetry considered at $k_x = \pi/a_0$ also acts as a pseudo-fermionic time reversal symmetry. The symmetry operator $\widehat{\mathcal{T}}'' = \widehat{A}_2\widehat{\mathcal{K}}$, with $\widehat{A}_2 = \widehat{G}_{1/2}(k_x = \pi/a_0) \circ \widetilde{T}'$ and $\widetilde{T}' : t \to -t - 2\bar{\phi}/\Omega$ satisfies $(\widehat{\mathcal{T}}'')^2 = -1$. Despite the system no longer having chiral symmetry, when a domain wall is formed from left and right domains having phases $(\phi_1^L, \phi_2^L) = (\phi_1, \phi_2)$ and $(\phi_1^R, \phi_2^R) = (\phi_2 + \pi, \phi_1 + \pi)$, the system becomes inversion symmetric and there still remain degenerate $\pi$ modes localized to the domain wall, as long as the difference between $\phi_1$ and $\phi_2$ is not too close to $\pi$, in which case the gap closes. See End Matter for analytical expressions for these edge modes and their transformation under $\widehat{\mathcal{T}}''$.

While the presented pseudo fermionic TR symmetries may be broken in a finite lattice, the edge modes remain degenerate with the formation of an appropriate domain wall, provided the lattice is sufficiently large (e.g., exceeding localization of the modes). We also note that here we are not interested in topological robustness of the edge states and investigating the pseudo-fermionic TR symmetries as a route to increased robustness against perturbations. Rather, we wish to explore these symmetries to enable new pathways for engineering synthetic degrees of freedom, which can be manipulated on demand to allow for increased modal control and quantum information processing.

*Numerical tight-binding results*—The band structure and domain wall eigenstates for both protocols are obtained numerically from the Floquet Hamiltonian

$$\widehat{H}_F = \frac{i}{T}\operatorname{Log}(\widehat{U}(T)), \tag{14}$$

where $\widehat{U}(T) = \mathbb{T}\exp\left(-i\int_0^T \widehat{H}(t)\,dt\right)$ is the full period time-evolution operator, with $\mathbb{T}$ denoting time-ordering. The logarithm is taken with a proper branch cut so the spectrum is between 0 and $\Omega$. The spectrum obtained is shown in Fig. 2(a). Results for a domain wall between lattices with $\phi_2 = 0$ and $\phi_2 = \pi$ (consisting of 320 sites in total with the lattice with $\phi_2 = \pi$ to be right of the domain wall) is shown in Fig. 2(b) and unveil the presence of four degenerate modes in the bulk gap. Two modes of these modes are confined to the domain wall while the other two reside on each edge of the finite lattice. In Figs. 2(c-d), the real and imaginary parts of the eigenstates of the edge modes confined to the domain wall are plotted. The modes were constructed by projecting the finite $\widehat{S}_z(T)$ operator onto the two domain wall edge mode subspace and diagonalizing the resulting operator. The edge modes localized to the domain wall, calculated from the Floquet Hamiltonian $\widehat{H}_F$, correspond to the pseudo-spin-full state (evaluated at $t = T$). The time-dependent pseudo-spin-full solutions evaluated at $t = T$ found from the analytic derivation are

$$\left|\psi_{\uparrow/\downarrow}(T)\right\rangle = -\frac{1}{\sqrt{2}}\sum_n f_n(T)\left(\pm\left|n, w_2\right\rangle + \left|n, w_4\right\rangle\right), \tag{15}$$

and are in excellent agreement with the edge modes found numerically from the Floquet Hamiltonian.

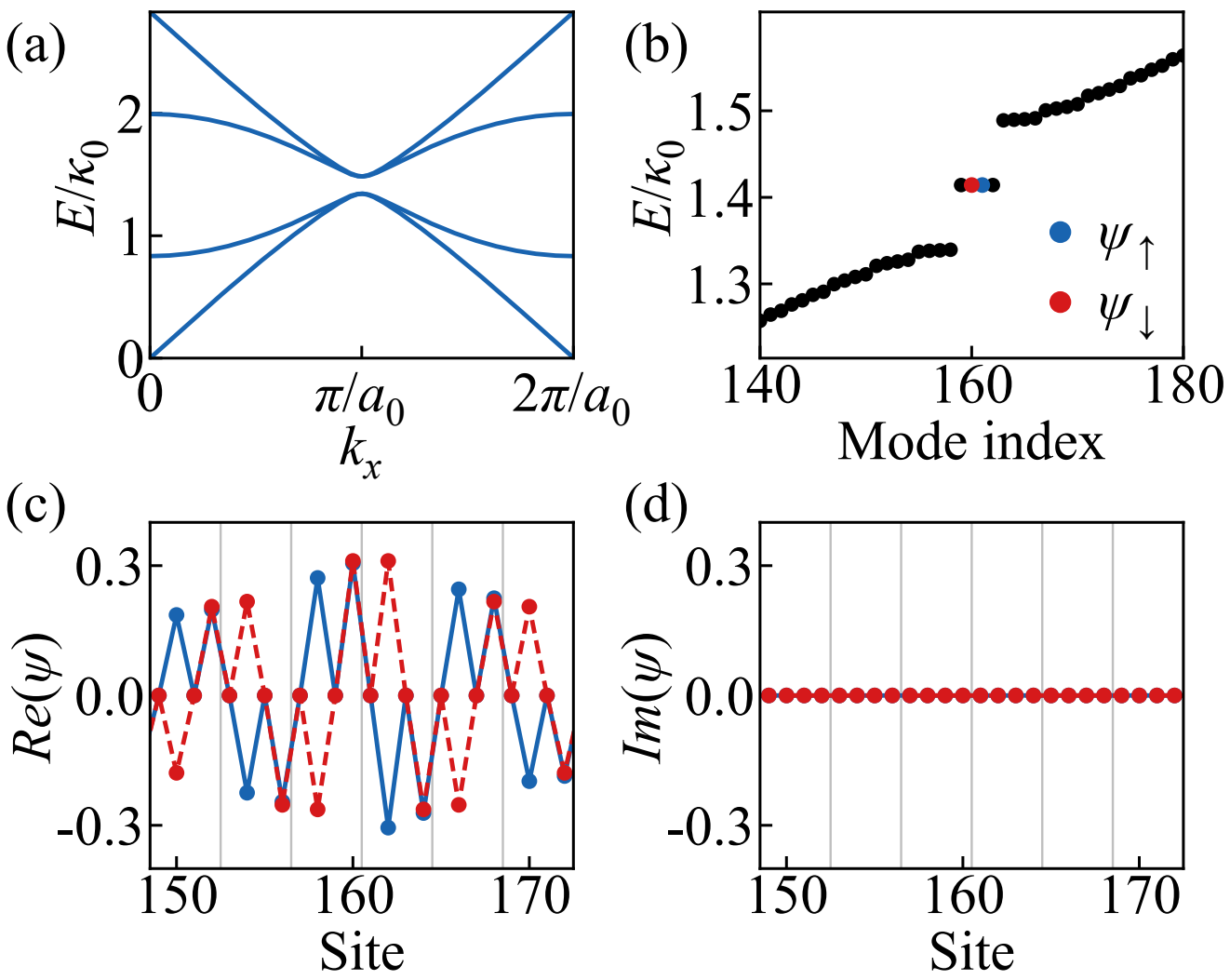

FIG. 2: Numerical results from the Floquet Hamiltonian for protocol (1). (a) Bulk band structure with $\Delta_2 = 0.2\kappa_0$. (b) Domain wall quasienergy spectrum showing four degenerate modes at $E = \Omega/2$. Two of the modes are located at the central domain wall. (c,d) real and imaginary parts of the eigenstates of the domain wall edge modes. Vertical gray bars are plotted to differentiate different unit cells.

For protocol (2), we plot the quasienergy spectrum of the domain wall with $(\phi_1^L, \phi_2^L) = (0, \theta)$ and $(\phi_1^R, \phi_2^R) = (\theta + \pi, \pi)$ in Fig. 3(a) as $\theta$ is varied. For a particular configuration of phases,$(\phi_1^L, \phi_2^L) = (0, \pi/2)$ and $(\phi_1^R, \phi_2^R) = (3\pi/2, \pi)$, the quasienergy spectrum is plotted and the real and imaginary parts of the eigenstates are shown in Figs. 3(b-d). The modes were constructed in a similar manner as for the numerical modes in protocol (1) but using the pseudospin operator, $\widehat{S}_z^{(2)}(t) = \widehat{S}_z(t + \bar{\phi}/\Omega)$, which is the pseudospin operator associated with protocol (2). The modes are in great agreement with the analytical expressions for the pseudospin states (End Matter).

*Pseudo-spin-flip operation*—The presence of two independent mass terms in the effective Hamiltonian allows for enhanced control of the pseudo-spin degree of freedom and allows for the implementation of quantum gate operations. In particular, as a proof of concept, here we demonstrate how an additional adiabatic temporal evolution of the system can generate a unitary transformation which functions as a pseudo-spin-flip (X-gate) operation. Focusing on a domain wall constructed from protocol (1) (with left and right domains having phases $\phi_2$ and $\phi_2 + \pi$, respectively), we vary $\phi_2$ adiabatically from $\phi_2 = \phi_0$ to $\phi_2 = \phi_0 + \pi$. The resulting operation defined in the same effective Floquet subspace of Eq. (3) takes the form:

$$\widehat{X} = \begin{pmatrix} 0 & 0 & i & 0 \\ 0 & 0 & 0 & i \\ i & 0 & 0 & 0 \\ 0 & i & 0 & 0 \end{pmatrix} \tag{16}$$

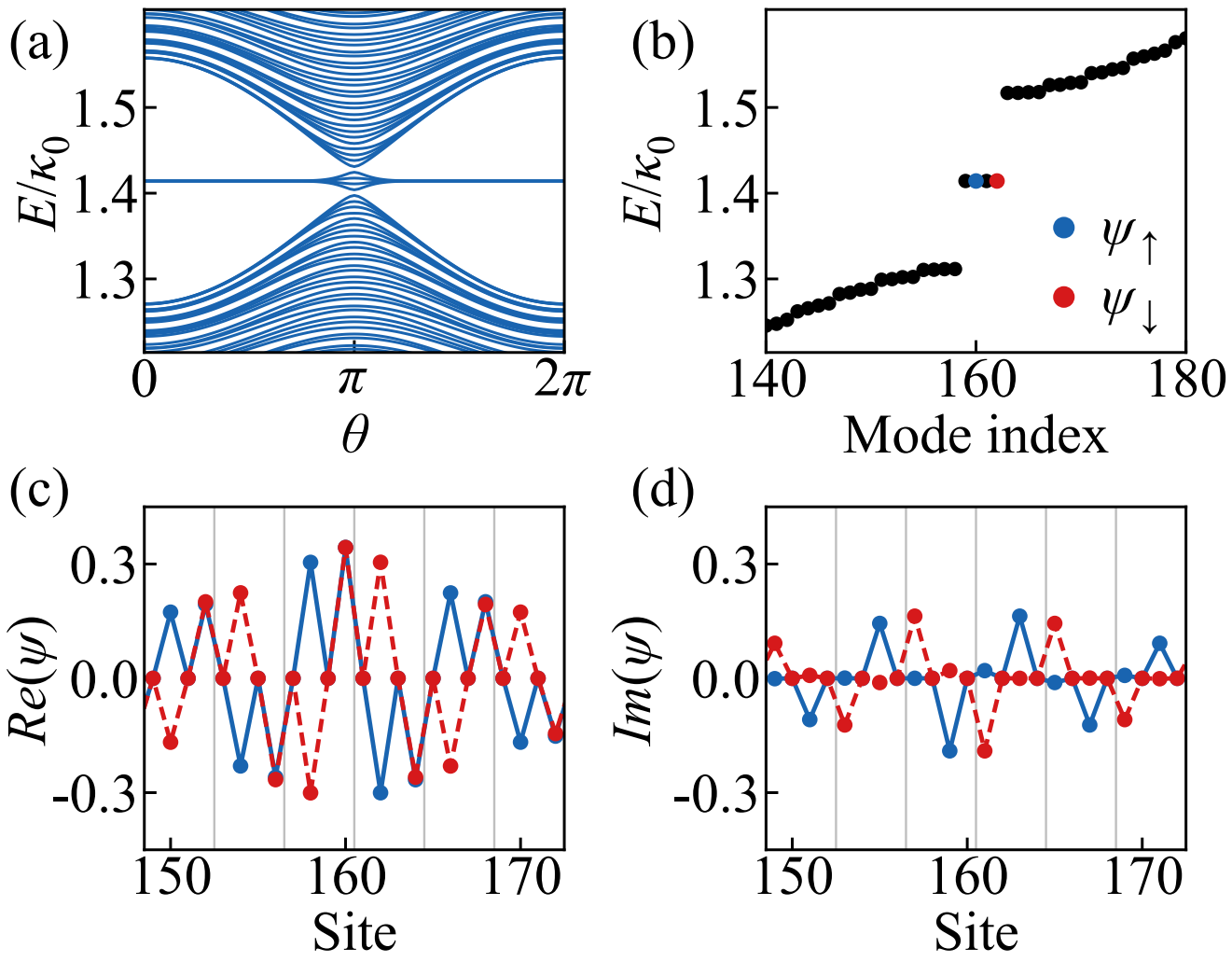

FIG. 3: Edge modes and spectrum of the domain wall for protocol (2) with $\Delta_1 = \Delta_2 = 0.2\kappa_0$. (a) Quasienergy spectrum versus $\theta$ for a domain wall between domains with $(\phi_1^L, \phi_2^L) = (0, \theta)$ and $(\phi_1^R, \phi_2^R) = (\theta + \pi, \pi)$. (b) Quasienergy spectrum from a domain wall between lattices with $(\phi_1^L, \phi_2^L) = (0, \pi/2)$ and $(\phi_1^R, \phi_2^R) = (3\pi/2, \pi)$ and (c) real and (d) imaginary parts of the eigenstates of the localized edge modes of the domain wall.

(End Matter). This operation flips the pseudo-spin, up to a pseudo-spin independent phase factor of $i$.

By time-evolving the eigenstates of the Floquet Hamiltonian, the time-dependent pseudo-spin modes, $|\psi_\uparrow(t)\rangle$ and $|\psi_\downarrow(t)\rangle$, were numerically obtained for protocol (1) with $\phi_2 = 0$. The expectation values of $\widehat{S}_z(t)$ throughout one Floquet period are shown in Fig. 4(a). The expectation values remaining close to $+1$ and $-1$ confirming the validity of the time-dependent pseudo-spin operator and demonstrating that the modes have well-defined pseudo-spin throughout the entire period. To verify the pseudo-spin-flip operation described above, the initial $|\psi_\uparrow(t)\rangle$ and $|\psi_\downarrow(t)\rangle$ states are adiabatically evolved as $\phi_2$ is varied from 0 to $\pi$ over 41 Floquet periods. The expectation value of $\widehat{S}_z(T)$ is evaluated at the end of each period as shown in Fig. 4(b). The exchange of the pseudo-spin expectation values over the evolution demonstrates that the adiabatic evolution implements a desirable pseudo-spin-flip.

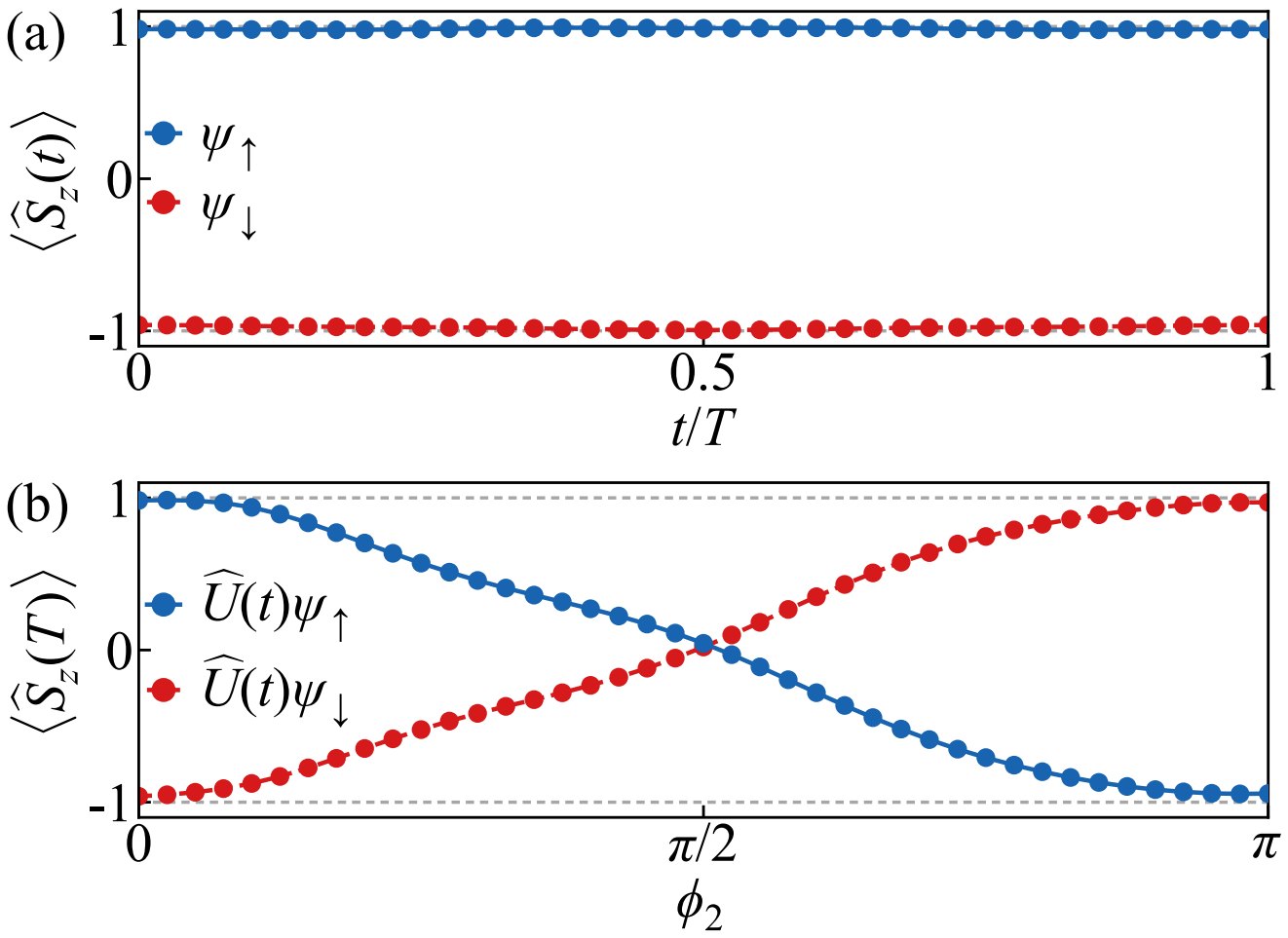

FIG. 4: Expectation values of the pseudo-spin for edge modes under protocol (1) for a system with 160 sites with $\Delta_2 = 0.4\kappa_0$. (a) Expectation value of $\widehat{S}_z(t)$ for the numerically evaluated pseudo-spin $\psi_\uparrow$ and $\psi_\downarrow$ modes throughout one Floquet period with fixed $\phi_2 = 0$. (b) $\widehat{S}_z(T)$ expectation values evaluated at the end of each Floquet period as $\phi_2$ is adiabatically varied from 0 to $\pi$ over 41 periods, demonstrating a pseudo-spin-flip.

*Concluding remarks*—Here we introduced a new approach to generate synthetic degrees of freedom based on hybrid space-time symmetries attained by Floquet engineering. By considering a Floquet modulated 1D lattice with four sites in a unit cell, we are able to produce an effective Dirac-like Hamiltonian acting on a four-spinor with pseudo-spin protected by the hybrid space-time symmetries, while properly chosen modulation protocols allow introduction of synthetic gauge fields required to open topological band gaps. The formation of a domain wall between appropriately modulated lattices gives rise to the appearance of degenerate edge modes carrying a pseudo-spin degree of freedom. Analytical considerations confirm that these modes are related to one another by a pseudo-fermionic TR symmetry arising from an underlying space-time symmetry of the lattice. We also show that such Floquet engineered pseudo-spins can be manipulated by applying a proper adiabatic evolution and demonstrate a pseudo-spin-flip (X-gate) operation of the pseudo-spin-carrying edge states. This study shows the power of Floquet engineering for controlling the modal structure of time-modulated systems and motivates further investigation into how such emergent degrees of freedom can be utilized within different physical platforms where pseudo-spins can be used for quantum information encoding.

*Acknowledgments*— A.B.K. acknowledges support by the Simons Collaboration on Extreme Wave Phenomena and NSF-AFRL REFLEQTS program award # 2529072. A.F.N. is supported in part by the Japan Science and Technology Agency (JST) [via the CREST Quantum Frontiers program Grant No. JPMJCR24I2,the Quantum Leap Flagship Program (Q-LEAP), the Moonshot R&D Grant Number JPMJMS256E, and the ASPIRE program (Grant Number JPMJAP2513)]. All figures were reviewed and verified by the authors.

*Data availability*— The data that support the findings of this article are not publicly available. The data are available from the authors upon reasonable request.

---

[1] A. B. Khanikaev, S. Hossein Mousavi, W.-K. Tse, M. Kargarian, A. H. MacDonald, and G. Shvets, Photonic topological insulators., Nature Materials **12**, 233 (2013).

[2] A. B. Khanikaev and G. Shvets, Two-dimensional topological photonics, Nature Photonics **11**, 763 (2017).

[3] H. Xue, Y. Yang, and B. Zhang, Topological acoustics, Nature Reviews Materials **7**, 974 (2022).

[4] C. L. Kane and T. C. Lubensky, Topological boundary modes in isostatic lattices, Nature Physics **10**, 39 (2014).

[5] T. Karzig, C.-E. Bardyn, N. H. Lindner, and G. Refael, Topological Polaritons, Physical Review X **5**, 031001 (2015).

[6] A. Blanco-Redondo, B. Bell, D. Oren, B. J. Eggleton, and M. Segev, Topological protection of biphoton states, Science **362**, 568 (2018).

[7] M. J. Zakeri, A. Perez-Leija, and A. Blanco-Redondo, High-dimensional topological photonic entanglement, Science **391**, 1379 (2026).

[8] J. Gao, Z.-S. Xu, Z. Yang, V. Zwiller, and A. W. Elshaari, Quantum topological photonics with special focus on waveguide systems, npj Nanophotonics **1**, 34 (2024).

[9] M. Z. Hasan and C. L. Kane, *Colloquium* : Topological insulators, Reviews of Modern Physics **82**, 3045 (2010).

[10] S. Ryu, A. P. Schnyder, A. Furusaki, and A. W. W. Ludwig, Topological insulators and superconductors: tenfold way and dimensional hierarchy, New Journal of Physics **12**, 065010 (2010).

[11] L.-H. Wu and X. Hu, Scheme for Achieving a Topological Photonic Crystal by Using Dielectric Material, Physical Review Letters **114**, 223901 (2015).

[12] S. Lannebère and M. G. Silveirinha, Photonic analogues of the Haldane and Kane-Mele models, Nanophotonics **8**, 1387 (2019).

[13] M. Tymczyszyn and E. McCann, One-dimensional topology and topolectrics of nonsymmorphic Kramers degenerate systems, Physical Review B **113**, 155422 (2026).

[14] K. Shiozaki, M. Sato, and K. Gomi, $Z_2$ topology in nonsymmorphic crystalline insulators: Möbius twist in surface states, Physical Review B **91**, 155120 (2015).

[15] L. Lu, C. Fang, L. Fu, S. G. Johnson, J. D. Joannopoulos, and M. Soljačić, Symmetry-protected topological photonic crystal in three dimensions, Nature Physics **12**, 337 (2016).

[16] M. S. Rudner and N. H. Lindner, Band structure engineering and non-equilibrium dynamics in Floquet topological insulators, Nature Reviews Physics **2**, 229 (2020).

[17] N. H. Lindner, G. Refael, and V. Galitski, Floquet topological insulator in semiconductor quantum wells, Nature Physics **7**, 490 (2011).

[18] X. Xu, Q. Wu, H. Chen, H. Nassar, Y. Chen, A. Norris, M. Haberman, and G. Huang, Physical Observation of a Robust Acoustic Pumping in Waveguides with Dynamic Boundary, Physical Review Letters **125**, 253901 (2020).

[19] G. Usaj, P. M. Perez-Piskunow, L. E. F. Foa Torres, and C. A. Balseiro, Irradiated graphene as a tunable Floquet topological insulator, Physical Review B **90**, 115423 (2014).

[20] J.-i. Inoue and A. Tanaka, Photoinduced Transition between Conventional and Topological Insulators in Two-Dimensional Electronic Systems, Physical Review Letters **105**, 017401 (2010).

[21] K. Akbari, F. Nori, and S. Hughes, Floquet Engineering the Quantum Rabi Model in the Ultrastrong Coupling Regime, Physical Review Letters **134**, 063602 (2025).

[22] Y. I. Rodionov, K. I. Kugel, and F. Nori, Floquet spectrum and driven conductance in Dirac materials: Effects of Landau-Zener-Stückelberg-Majorana interferometry, Physical Review B **94**, 195108 (2016).

[23] K. Akbari, F. Nori, and S. Hughes, Floquet Quasienergy-Resolved Dissipation, Dynamics, and Spectroscopy in Ultrastrong Cavity-QED (2026), arXiv:2606.31108 [quant-ph].

[24] T. Morimoto, H. C. Po, and A. Vishwanath, Floquet topological phases protected by time glide symmetry, Physical Review B **95**, 195155 (2017).

[25] J. Jin, L. He, J. Lu, E. J. Mele, and B. Zhen, Floquet Quadrupole Photonic Crystals Protected by Space-Time Symmetry, Physical Review Letters **129**, 063902 (2022).

[26] M. S. Rudner, N. H. Lindner, E. Berg, and M. Levin, Anomalous Edge States and the Bulk-Edge Correspondence for Periodically Driven Two-Dimensional Systems, Physical Review X **3**, 031005 (2013).

[27] T. Kitagawa, E. Berg, M. Rudner, and E. Demler, Topological characterization of periodically driven quantum systems, Physical Review B **82**, 235114 (2010).

[28] J. K. Asbóth, B. Tarasinski, and P. Delplace, Chiral symmetry and bulk-boundary correspondence in periodically driven one-dimensional systems, Physical Review B **90**, 125143 (2014).

[29] R. Roy and F. Harper, Periodic table for Floquet topological insulators, Physical Review B **96**, 155118 (2017).

[30] Q. Cheng, Y. Pan, H. Wang, C. Zhang, D. Yu, A. Gover, H. Zhang, T. Li, L. Zhou, and S. Zhu, Observation of Anomalous $\pi$ Modes in Photonic Floquet Engineering, Physical Review Letters **122**, 173901 (2019).

[31] M. C. Rechtsman, J. M. Zeuner, Y. Plotnik, Y. Lumer, D. Podolsky, F. Dreisow, S. Nolte, M. Segev, and A. Szameit, Photonic Floquet topological insulators, Nature **496**, 196 (2013).

[32] S. Mukherjee and M. C. Rechtsman, Observation of Floquet solitons in a topological bandgap, Science **368**, 856 (2020).

[33] Y. Lumer, Y. Plotnik, M. C. Rechtsman, and M. Segev, Self-Localized States in Photonic Topological Insulators, Physical Review Letters **111**, 243905 (2013).

[34] L. J. Maczewsky, J. M. Zeuner, S. Nolte, and A. Szameit,

Observation of photonic anomalous Floquet topological insulators, Nature Communications **8**, 13756 (2017).

[35] L. J. Maczewsky, B. Höckendorf, M. Kremer, T. Biesenthal, M. Heinrich, A. Alvermann, H. Fehske, and A. Szameit, Fermionic time-reversal symmetry in a photonic topological insulator, Nature Materials **19**, 855 (2020).

[36] M. S. Kirsch, Y. Zhang, M. Kremer, L. J. Maczewsky, S. K. Ivanov, Y. V. Kartashov, L. Torner, D. Bauer, A. Szameit, and M. Heinrich, Nonlinear second-order photonic topological insulators, Nature Physics **17**, 995 (2021).

[37] I. L. Garanovich, S. Longhi, A. A. Sukhorukov, and Y. S. Kivshar, Light propagation and localization in modulated photonic lattices and waveguides, Physics Reports **518**, 1 (2012).

[38] W. Song, Y. Chen, H. Li, S. Gao, S. Wu, C. Chen, S. Zhu, and T. Li, Gauge-induced floquet topological states in photonic waveguides, Laser & Photonics Reviews **15**, 2000584 (2021).

[39] X. Li, T. Jiang, C. Xia, G. Xin, and W. Zhang, Adiabatic transition between Floquet and Bloch topological modes, Physical Review A **113**, 063513 (2026).

[40] Y. V. Kartashov and D. A. Zezyulin, Localized Floquet modes in arrays of out-of-phase curved waveguides with a quasiperiodic modulation, Physical Review A **112**, 033538 (2025).

[41] L. K. Upreti, Engineering symmetry-protected topological states in waveguide arrays, Physical Review B **114**, 105129 (2026).

[42] M. Bellec, C. Michel, H. Zhang, S. Tzortzakis, and P. Delplace, Non-diffracting states in one-dimensional floquet photonic topological insulators, Europhysics Letters **119**, 14003 (2017).

[43] A. Blanco-Redondo, I. Andonegui, M. J. Collins, G. Harari, Y. Lumer, M. C. Rechtsman, B. J. Eggleton, and M. Segev, Topological Optical Waveguiding in Silicon and the Transition between Topological and Trivial Defect States, Physical Review Letters **116**, 163901 (2016).

[44] J. Lu, L. He, Z. Addison, E. J. Mele, and B. Zhen, Floquet Topological Phases in One-Dimensional Nonlinear Photonic Crystals, Physical Review Letters **126**, 113901 (2021).

[45] J. Jin, L. He, J. Lu, L. Chang, C. Shang, J. E. Bowers, E. J. Mele, and B. Zhen, Towards Floquet Chern insulators of light, Nature Nanotechnology **20**, 1574 (2025).

[46] E. Lustig, Y. Sharabi, and M. Segev, Topological aspects of photonic time crystals, Optica **5**, 1390 (2018).

[47] J. Song, J. Jin, L. He, and B. Zhen, Floquet topological phases in nonlinear photonic crystals driven in space and time [Invited], Optical Materials Express **15**, 798 (2025).

[48] W. P. Su, J. R. Schrieffer, and A. J. Heeger, Solitons in Polyacetylene, Physical Review Letters **42**, 1698 (1979).

[49] J. K. Asbóth, L. Oroszlány, and A. Pályi, *A Short Course on Topological Insulators*, Lecture Notes in Physics, Vol. 919 (Springer International Publishing, Cham, 2016).

# End Matter

## Effective Hamiltonian Derivation

In this section, we derive the effective Hamiltonian when $\Delta_1 = 0$ (protocol (1)]. We take the time-dependent tight-binding Hamiltonian that satisfies $H(k_x, t)\Psi(t) = i\frac{d}{dt}\Psi(t)$ and expand the Hamiltonian in Floquet orders. By using the form $\Psi(t)$ from the Floquet theorem, $\Psi(t) = e^{-iEt} \sum_m e^{-im\Omega t} \psi_m$, we obtain the Floquet eigenvalue problem for $E$

$$
\begin{pmatrix}
\ddots & \ddots & 0 & 0 & 0 \\
\ddots & H_0 + \Omega & H_{-1} & 0 & 0 \\
0 & H_1 & H_0 & H_{-1} & 0 \\
0 & 0 & H_1 & H_0 - \Omega & \ddots \\
0 & 0 & 0 & \ddots & \ddots
\end{pmatrix}
\begin{pmatrix}
\vdots \\ \psi_1 \\ \psi_0 \\ \psi_{-1} \\ \vdots
\end{pmatrix}
= E
\begin{pmatrix}
\vdots \\ \psi_1 \\ \psi_0 \\ \psi_{-1} \\ \vdots
\end{pmatrix}
\tag{17}
$$

where

$$
\widehat{H}_m = \frac{1}{T} \int_0^T e^{im\Omega t} \widehat{H}(k_x, t) dt. \tag{18}
$$

By only considering Floquet orders $m = -1, 0, 1$ we obtain the truncated Hamiltonian which takes the form

$$
\tilde{H} = \begin{pmatrix}
H_0 + \Omega & H_{-1} & 0 \\
H_1 & H_0 & H_{-1} \\
0 & H_1 & H_0 - \Omega
\end{pmatrix}. \tag{19}
$$

We use the unitary matrix

$$
\widehat{V} = \begin{pmatrix}
\frac{1}{\sqrt{2}} & -\frac{1}{2} & 0 & \frac{1}{2} \\
0 & -\frac{1}{2} & \frac{1}{\sqrt{2}} & -\frac{1}{2} \\
-\frac{1}{\sqrt{2}} & -\frac{1}{2} & 0 & \frac{1}{2} \\
0 & \frac{1}{2} & \frac{1}{\sqrt{2}} & \frac{1}{2}
\end{pmatrix} \tag{20}
$$

which diagonalizes $H_0$ at $k_x = \pi/a_0$ to construct $\widehat{U}_1 = \mathbb{1}_3 \otimes \widehat{V}$. This transformation is applied to $\tilde{H}$, resulting in the Hamiltonian $\tilde{H}^{'}$ which is a sum of a diagonal matrix,$\tilde{H}_0^{'}$, and off diagonal matrix, $\tilde{H}_p$, which vanishes if there is no Floquet modulation:

$$
\tilde{H}^{'} = \tilde{H}_0^{'} + \tilde{H}_p = \widehat{U}_1 \tilde{H} \widehat{U}_1^\dagger, \tag{21}
$$

where

$$
\begin{aligned}
\tilde{H}_0^{'} = \mathrm{diag}(&\Omega - \sqrt{2}\kappa_0, \Omega - \sqrt{2}\kappa_0, \Omega + \sqrt{2}\kappa_0, \Omega + \sqrt{2}\kappa_0 \\
&, -\sqrt{2}\kappa_0, -\sqrt{2}\kappa_0, \sqrt{2}\kappa_0, \sqrt{2}\kappa_0 \\
&, -\Omega - \sqrt{2}\kappa_0, -\Omega - \sqrt{2}\kappa_0, -\Omega + \sqrt{2}\kappa_0 - \Omega + \sqrt{2}\kappa_0).
\end{aligned} \tag{22}
$$

When the modulation frequency is precisely $\Omega = 2\sqrt{2}\kappa_0$, in the limit of zero modulation strength, four diagonal elements of $\tilde{H}_0^{'}$ become degenerate with value $2\sqrt{2}\kappa_0$. We project onto this four dimensional subspace, expand near $k_x = \pi/a_0 + \delta k_x$ to first order in $\delta k_x$ and neglect terms proportional to $\delta k_x \Delta_2$, to arrive at an effective Hamiltonian $\widehat{H}_{\mathrm{eff}}^{'} = (\widehat{P}\tilde{H}^{'}\widehat{P}^\dagger)_{1:4,1:4}$, where $\widehat{P}$ is a permutation matrix which brings the degenerate diagonal elements to the upper $4 \times 4$ block and restrict to this subspace which is denoted by the subscripts. By dropping the identity component, the effective Hamiltonian becomes

$$
\widehat{H}_{\mathrm{eff}}^{(1)'}(\phi_2) = \begin{pmatrix} 0 & -iv_d\delta k_x & 0 & \alpha \\ iv_d\delta k_x & 0 & \alpha & 0 \\ 0 & \alpha^* & 0 & -iv_d\delta k_x \\ \alpha^* & 0 & iv_d\delta k_x & 0 \end{pmatrix} \tag{23}
$$

where $\alpha = -\frac{\Delta_2}{2\sqrt{2}}e^{i\phi_2}$. We apply the transformation

$$
\widehat{W} = \frac{1}{\sqrt{2}} \begin{pmatrix} \mathbb{1} & \mathbb{1} \\ \mathbb{1} & -\mathbb{1} \end{pmatrix} \tag{24}
$$

to obtain

$$
\widehat{H}_{\mathrm{eff}}^{(1)} = \begin{pmatrix} v_D\delta k_x\sigma_y - m_1\sigma_x & im_2\sigma_x \\ -im_2\sigma_x & v_D\delta k_x\sigma_y + m_1\sigma_x \end{pmatrix}, \tag{25}
$$

with $m_1 = \frac{\Delta_2}{2\sqrt{2}}\cos(\phi_2)$ and $m_2 = \frac{\Delta_2}{2\sqrt{2}}\sin(\phi_2)$ which reduces to the effective Hamiltonian in Eq. (5) when $\phi_2 = 0$.

## Additional Mode Profiles

For a domain wall driven according to protocol (2), formed between two lattices with $(\phi_1^L, \phi_2^L) = (\phi_1, \phi_2)$ and $(\phi_1^R, \phi_2^R) = (\phi_2 + \pi, \phi_1 + \pi)$, the analytical expressions for the degenerate pseudospin edge modes are given by

$$
\begin{aligned}
\left|\psi_\uparrow^{(2)}(t)\right\rangle = &\sum_n g_n(t)[-i\sin(\alpha)\left|n, w_3\right\rangle \\
&+ \frac{1}{\sqrt{2}}\cos(\alpha)\left|n, w_2\right\rangle + \frac{1}{\sqrt{2}}\cos(\alpha)\left|n, w_4\right\rangle]
\end{aligned} \tag{26}
$$

$$
\begin{aligned}
\left|\psi_\downarrow^{(2)}(t)\right\rangle = &\sum_n g_n(t)[i\sin(\alpha)\left|n, w_1\right\rangle \\
&- \frac{1}{\sqrt{2}}\cos(\alpha)\left|n, w_2\right\rangle + \frac{1}{\sqrt{2}}\cos(\alpha)\left|n, w_4\right\rangle]
\end{aligned} \tag{27}
$$

where

$$
g_n(t) = (-1)^n \sqrt{\frac{M}{a_0\kappa_0}} e^{-\frac{M}{a_0\kappa_0}|x_n|} e^{-iEt} e^{i\Omega t/2}, \tag{28}
$$

$M = 2\Delta|\cos((\phi_1 - \phi_2)/2)|$, and $\alpha = \frac{1}{2}(\Omega t + \overline{\phi})$. The pseudo-TR symmetry for this case, $\mathcal{T}^{''}$, transforms these edge modes into one another in the following manner: $\mathcal{T}^{''}\psi_{\uparrow/\downarrow}(z) = \mp e^{i\overline{\phi}}\psi_{\downarrow/\uparrow}(z)$. The half-unit-cell translation present in $\mathcal{T}^{''}$ is given by

$$
\widehat{G}_{1/2}(k_x) = \begin{pmatrix} 0 & 0 & e^{ik_x a_0} & 0 \\ 0 & 0 & 0 & e^{ik_x a_0} \\ 1 & 0 & 0 & 0 \\ 0 & 1 & 0 & 0 \end{pmatrix}. \tag{29}
$$

For a domain wall driven according to protocol (1) with $\phi_2 = 0$ domain to the right of the $\phi_2 = \pi$ domain, the edge mode solutions are $|\psi_{\uparrow,2}(t)\rangle = |\psi_\downarrow(t + T/2)\rangle$ and $|\psi_{\downarrow,2}(t)\rangle = |\psi_\uparrow(t + T/2)\rangle$. These modes are still eigenstates of $\widehat{S}_z(t)$, with $\langle\psi_{\uparrow,2}(t)|\,\widehat{S}_z(t)\,|\psi_{\uparrow,2}(t)\rangle = 1$ and $\langle\psi_{\downarrow,2}(t)|\,\widehat{S}_z(t)\,|\psi_{\downarrow,2}(t)\rangle = -1$.

## Quantum Gate

A pseudospin-flip gate is realized in protocol (1) by adiabatically varying $\phi_2$ in the modulation protocol of a domain wall. The domain wall considered is constructed with a domain with $\phi_2 = \phi_0$ to the left and $\phi_2 = \phi_0 + \pi$ on the right.

The angle $\phi_2$ appears in Eq. (23) as the argument of the complex mass term $\alpha$. The operator

$$
\widehat{R}_z(\theta) = \begin{pmatrix} \mathrm{e}^{\frac{i\theta}{2}} & 0 & 0 & 0 \\ 0 & \mathrm{e}^{\frac{i\theta}{2}} & 0 & 0 \\ 0 & 0 & \mathrm{e}^{-\frac{i\theta}{2}} & 0 \\ 0 & 0 & 0 & \mathrm{e}^{-\frac{i\theta}{2}} \end{pmatrix} \tag{30}
$$

performs a rotation of this mass angle by an angle $\theta$: $\widehat{H}_{\mathrm{eff}}^{(1)'}(\phi_2 + \theta) = \widehat{R}_z(\theta)\widehat{H}_{\mathrm{eff}}^{(1)'}(\phi_2)\widehat{R}_z(\theta)^\dagger$. The effective pseudospin states are defined in the same basis as the Hamiltonian in Eq. (25) which is related to Eq. (23) by the operator $\widehat{W}$. Therefore, the process of evolving $\phi_0$ from 0 to $\pi$ within a domain wall corresponds to applying the operation $\widehat{X} = \widehat{W}\widehat{R}_z(\pi)\widehat{W}^\dagger$ on the pseudospin states, which is the operator given in Eq. (16).

# Supplemental Material for “Floquet-Engineered Pseudo-Spins Protected by Space-Time Symmetries”

Foster Sabatino[1,4],[*] Franco Nori[2,3], and Alexander Khanikaev[1,4][†]

[1] *CREOL, The College of Optics and Photonics, University of Central Florida, Orlando, Florida 32816, USA*
[2] *Center for Quantum Computing, RIKEN, Wakoshi, Saitama, 351-0198, Japan*
[3] *Physics Department, The University of Michigan, Ann Arbor, Michigan 48109-1040, USA and*
[4] *Department of Physics, University of Central Florida, Orlando, Florida 32816, USA*

## CONTINUUM EDGE MODE SOLUTIONS

We are interested in the edge mode solutions arising from a domain wall between a lattice with $\phi_2 = 0$ and $\phi_2 = \pi$. We formulate the continuum problem by making $\Delta_2$ a continuous function of $x$,

$$\Delta_2(x) = \begin{cases} \Delta & x \leq 0 \\ -\Delta & x > 0 \end{cases} \tag{1}$$

and we use the real-space representation of the momentum operator, $\delta k_x \to -i\partial/\partial x$, which, for each pseudospin block, Eq. (5) in the main text, yields a coupled pair of first order differential equations. The solutions within each subspace are found in a straightforward manner, yielding the solutions

$$\left|\psi_{\uparrow}^{\text{eff}}(x)\right\rangle = \sqrt{\frac{\Delta}{a_0 \kappa_0}} e^{-\frac{\Delta}{a_0 \kappa_0}|x|} \begin{pmatrix} 0 \\ 0 \\ 0 \\ 1 \end{pmatrix}, \tag{2}$$

and

$$\left|\psi_{\downarrow}^{\text{eff}}(x)\right\rangle = \sqrt{\frac{\Delta}{a_0 \kappa_0}} e^{-\frac{\Delta}{a_0 \kappa_0}|x|} \begin{pmatrix} 1 \\ 0 \\ 0 \\ 0 \end{pmatrix}. \tag{3}$$

From these solutions in the effective pseudospin subspace we can apply a transformation to obtain the pseudospin solutions in the original expanded Floquet basis

$$\left|\psi_{\uparrow/\downarrow}^{F}(x)\right\rangle = \widehat{Q}^{\dagger} \left|\psi_{\uparrow/\downarrow}^{\text{eff}}(x)\right\rangle, \tag{4}$$

with $\widehat{Q} = \widehat{W}(\widehat{P}\widehat{U}_1)_{1:4,1:12}$. Then the time-dependent solutions can be constructed from $\psi_{\uparrow/\downarrow}(t) = e^{-iEt} \sum_m e^{-im\Omega t} (\psi_{\uparrow/\downarrow}^{F})_m$. In the basis that the effective Hamiltonian, Eq. (5) in the main text, is represented in, our effective pseudospin operator is taken to be

$$\widehat{S}_{z,\text{eff}} = \begin{pmatrix} -1 & 0 & 0 & 0 \\ 0 & -1 & 0 & 0 \\ 0 & 0 & 1 & 0 \\ 0 & 0 & 0 & 1 \end{pmatrix}. \tag{5}$$

By using the transformation $\widehat{Q}$, we can construct the corresponding time-dependent pseudospin operator. The effective pseudospin operator expressed in the expanded Floquet basis, $\widehat{S}_z^F = \widehat{Q}\widehat{S}_{z,\text{eff}}\widehat{Q}^{\dagger}$, takes the form

$$\widehat{S}_z^F = \begin{pmatrix} \mathbf{0} & S_{-1} & \mathbf{0} \\ S_{+1} & \mathbf{0} & \mathbf{0} \\ \mathbf{0} & \mathbf{0} & \mathbf{0} \end{pmatrix}, \tag{6}$$

where $\mathbf{0}$ is the $4 \times 4$ matrix of all zeros and $S_{-1}$ and $S_{-1}$ are also $4 \times 4$ matrices. The time-dependent operator $\widehat{S}_z(t)$ is constructed from the blocks of $\widehat{S}_z^F$ as

$$\begin{aligned} \widehat{S}_z(t) &= e^{i\Omega t} S_{-1} + e^{-i\Omega t} S_{+1} \\ &= \begin{pmatrix} \cos(t\Omega) & \dfrac{i\sin(t\Omega)}{\sqrt{2}} & 0 & -\dfrac{i\sin(t\Omega)}{\sqrt{2}} \\ -\dfrac{i\sin(t\Omega)}{\sqrt{2}} & 0 & \dfrac{i\sin(t\Omega)}{\sqrt{2}} & \cos(t\Omega) \\ 0 & -\dfrac{i\sin(t\Omega)}{\sqrt{2}} & -\cos(t\Omega) & -\dfrac{i\sin(t\Omega)}{\sqrt{2}} \\ \dfrac{i\sin(t\Omega)}{\sqrt{2}} & \cos(t\Omega) & \dfrac{i\sin(t\Omega)}{\sqrt{2}} & 0 \end{pmatrix}, \end{aligned} \tag{7}$$

which acts on the tight-binding site basis.

The same procedure can be carried out when $\Delta_1$ are $\Delta_2$ both equal to some $\Delta$ [protocol (2)], which results in an effective Hamiltonian

$$\widehat{H}_{\text{eff}}^{(2)'} = \begin{pmatrix} 0 & -iv_d \delta k_x & 0 & -\frac{\tilde{\Delta}}{2\sqrt{2}} \\ iv_d \delta k_x & 0 & -\frac{\tilde{\Delta}}{2\sqrt{2}} & 0 \\ 0 & -\frac{\tilde{\Delta}}{2\sqrt{2}} & 0 & -iv_d \delta k_x \\ -\frac{\tilde{\Delta}}{2\sqrt{2}} & 0 & iv_d \delta k_x & 0 \end{pmatrix}, \tag{8}$$

where $\tilde{\Delta} = \Delta(e^{i\phi_1} + e^{i\phi_2})$. This Hamiltonian can be block diagonalized using the unitary operator

$$\widehat{U} = \frac{1}{\sqrt{2}} \begin{pmatrix} e^{-\frac{i}{4}(\phi_1+\phi_2)} & -e^{\frac{i}{4}(\phi_1+\phi_2)} \\ e^{-\frac{i}{4}(\phi_1+\phi_2)} & e^{\frac{i}{4}(\phi_1+\phi_2)} \end{pmatrix} \otimes \sigma_0 \tag{9}$$

which results in the effective Hamiltonian

$$\widehat{H}_{\text{eff}}^{(2)} = \begin{pmatrix} v_D \delta k_x \sigma_y + M^{'} \sigma_x & 0 \\ 0 & v_D \delta k_x \sigma_y - M^{'} \sigma_x \end{pmatrix}, \tag{10}$$

where $M^{'} = M/(2\sqrt{2})$ and $M = 2\Delta|\cos\left(\frac{1}{2}(\phi_1 - \phi_2)\right)|$.

## CHIRAL TOPOLOGICAL INVARIANT

For the chiral symmetric modulation [protocol (1)], where $\Delta_1 = 0$ we evaluate the topological invariant characterizing the $\pi$ gap of 1D chiral symmetric systems. It is calculated from the half period time evolution operator

$$\widehat{U}(k_x, \frac{T}{2}) = \mathcal{P}\text{exp}[\int_0^{T/2} dz\, \widehat{H}(k_x, t)] = \begin{pmatrix} g_1 & g_2 \\ g_3 & g_4 \end{pmatrix} \quad (11)$$

in the basis where the chiral symmetry operator takes the form

$$\Sigma = \begin{pmatrix} \mathbb{1} & 0 \\ 0 & -\mathbb{1} \end{pmatrix}. \quad (12)$$

The expression of the invariant is given by

$$\nu_\pi = \frac{1}{2\pi i} \int dk \frac{d}{dk} \log \det(g_4) \quad (13)$$

[1, 2]. We numerically calculate this expression with the Hamiltonian in Eq. (1) of the main text with $\Delta_1 = 0$, $\Delta_2 = 0.2\kappa_0$, and the lattice constant $a_0$ and $\kappa_0$ are taken to be 1. The obtained values were $\nu_\pi = -1$ when $\phi_2 = 0$ and $\nu_\pi = 1$ when $\phi_2 = \pi$.

## SYNTHETIC GAUGE FIELD FROM FLOQUET MODULATION

By adding periodically modulated on-site terms to the Hamiltonian [Eq. (1) main text], a synthetic gauge field can arise, shifting the Dirac crossings away from $k_x = \pi/a_0$. The particular modulation consider is driving the on-site energies of the first and third sites, $\mu_1$ and $\mu_3$, as $\mu_1 = A_0 \cos(\Omega t)$ and $\mu_3 = -A_0 \cos(\Omega t)$. The resulting band structure with $A_0 = 0.2\kappa_0$ is shown in Fig. S1.

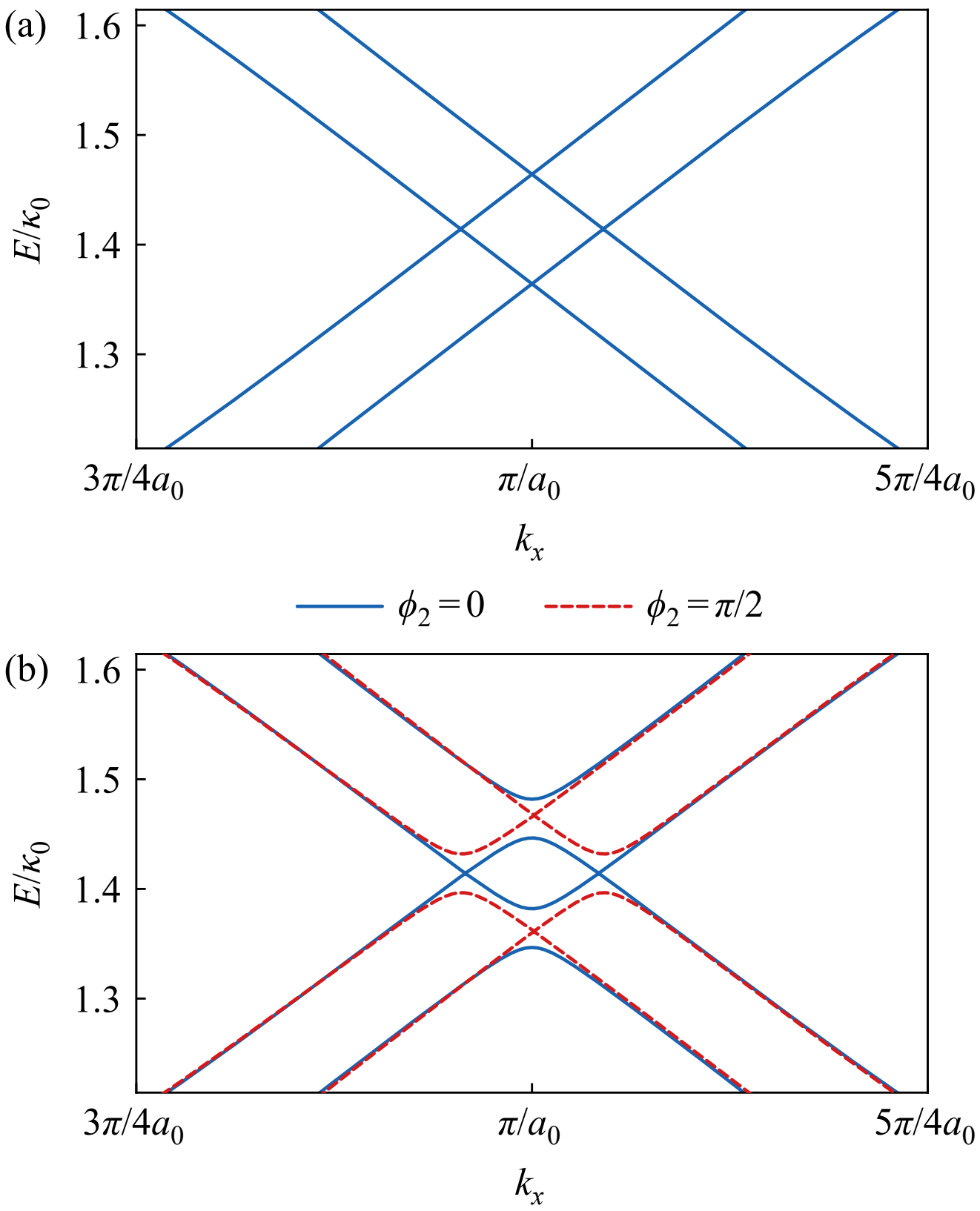

FIG. S1: Bulk band structures of lattice demonstrating synthetic gauge fields from the Floquet modulation with $\mu_1 = A_0 \cos(\Omega t)$ and $\mu_3 = -A_0 \cos(\Omega t)$ with $A_0 = 0.2\kappa_0$. (a) Pure gauge fields inducing a shift of the Dirac crossings and (b) gauge fields with the presence of mass terms with $\Delta_2 = 0.05\kappa_0$ with $\phi_2 = 0$ and $\pi/2$.

[*] Contact author: fhsabatino@gmail.com
[†] Contact author: alexander.khanikaev@ucf.edu

[1] J. K. Asbóth, B. Tarasinski, and P. Delplace, Chiral symmetry and bulk-boundary correspondence in periodically driven one-dimensional systems, Physical Review B **90**, 125143 (2014).

[2] T. Morimoto, H. C. Po, and A. Vishwanath, Floquet topological phases protected by time glide symmetry, Physical Review B **95**, 195155 (2017).